\documentclass[conference]{IEEEtran}
\IEEEoverridecommandlockouts
\usepackage{cite}
\usepackage{balance}
\usepackage{easybmat}
\usepackage{stfloats}
\usepackage{amsmath,amssymb,amsfonts}
\usepackage{graphicx}
\usepackage{textcomp}
\usepackage[linesnumbered,lined,boxed,commentsnumbered, ruled]{algorithm2e}
\usepackage{epstopdf}
\usepackage[printonlyused,withpage]{acronym}
\usepackage{caption}
\usepackage{subcaption}
\usepackage{algorithmic}

\usepackage[letterpaper, left=0.7in, right=0.7in, bottom=1in, top=0.7in]{geometry}

\newtheorem{thm}{Theorem}

\newtheorem{cor}{Corollary}
\newtheorem{rmk}{Remark}

\newenvironment{proof}{ \paragraph*{\hspace{-1em}Proof}}{\hfill$\square$}

\usepackage{xcolor}

\newcommand{\bs}[1]{\ensuremath{\boldsymbol{#1}}}
\newcommand{\mrm}[1]{\ensuremath{\text{#1}}}
\renewcommand{\vec}[1]{\ensuremath{\mathrm{vec}}}

\newcommand{\diag}{\mathrm{diag}} 

\newcommand{\comment}[1]{}

\acrodef{MISO}{multiple-input single-output}
\acrodef{MIMO}{multiple-input multiple-output}
\acrodef{SIMO}{single-input multiple-output}
\acrodef{SISO}{single-input single-output}
\acrodef{RIS}{reconfigurable intelligent surface}
\acrodef{OTA}{over-the-air}
\acrodef{TDD}{time division duplex}
\acrodef{SNR}{signal-to-noise ratio}
\acrodef{SIR}{signal-to-interference ratio}
\acrodef{MRT}{maximum ratio transmission}
\acrodef{MRC}{maximum ratio combining}
\acrodef{RHS}{right-hand side}
\acrodef{LHS}{left-hand side}
\acrodef{IID}{independent and identically distributed}

\begin{document}

\title{On the Closed-Form (Un-)Solvability of RIS Capacity Optimization in MISO/SIMO}
\author{Juan Vidal Alegr\'{i}a, Ove Edfors\\
\IEEEauthorblockA{Department of Electrical and Information Technology, Lund University, Lund, Sweden\\} 

\{juan.vidal\_alegria, ove.edfors\}@eit.lth.se}

\maketitle

\begin{abstract} 
We consider the closed-form characterization of reconfigurable intelligent surface (RIS) configuration maximizing capacity in single-input multiple-output (SIMO), equivalently multiple-input single-output (MISO), scenarios. Specifically, we want to check whether a closed form solution to this problem generally exists. Given the popularity of RIS as a key enabler for improving wireless communication links, we believe this is a fundamental question. Assuming direct channel blockage, we obtain a closed form solution for the $N=2$ RIS elements case. Although of limited practicality in itself, it may be a useful building-block for optimization algorithms in more general settings and, to the best of our knowledge, it has not been explicitly reported in previous work. For the $N=3$ case, and consequently for $N\geq3$, we show that a closed-form solution consisting of a finite expression of elementary functions does not exist in general. This form of closed-form unsolvability of the RIS configuration maximizing capacity problem is further generalized to arbitrary RIS-aided MIMO scenarios with or without direct channel blockage.
\end{abstract}

\section{Introduction}
\Ac{RIS} has established itself as a key technology to increase the capabilities of wireless communication systems \cite{ris_en_eff, ris_rate, ris_pw_scale, RIS}. Consisting of a set of passive reconfigurable elements whose reflection coefficient can be dynamically controlled, \ac{RIS} provides an cost- and energy-efficient way improve the characteristics of the wireless propagation channel. \Ac{RIS} can thus be exploited to achieve impressive beamforming gains \cite{ris_pw_scale, ris_scaling_law,RIS}, to increase multiplexing performance \cite{rank_impr,rank2, ris_orth}, or to limit interference \cite{int_nulling, ris_orth}, among other things, with its most significant metric for communications being capacity \cite{ris_rate,ris_pw_scale,RIS}.

In the recent years, there have been countless research works proposing capacity optimization algorithms for the \ac{RIS} reflection coefficients, often jointly with the multi-antenna precoding/equalizer, \cite{ris_rate,ris_pw_scale,RIS}. Some closed-form global optima have been characterized in specific settings, e.g., in the \ac{SISO} scenario \cite{RIS}, in the \ac{SIMO}/\ac{MISO} scenarios under rank-1 \ac{RIS}-to-multi-antenna-transceiver channels \cite{ris_rank1} (including the single-reflector case), as well as in asymptotic regimes which generally lead to approximate results \cite{ris_asymp}. A recent PhD thesis \cite{ris_thesis} provides a good summary of the available closed-form \ac{RIS} capacity optimal designs in the context of \ac{SIMO}/\ac{MISO}. The main message, however, is that we still do not have general closed-form globally optimum \ac{RIS} configurations for capacity maximization, even in the case of \ac{SIMO}/\ac{MISO} with direct channel blockage.

In this work, we study the availability of closed-form solutions for the \ac{RIS} capacity maximization problem in \ac{SIMO}/\ac{MISO} with direct channel blockage. The main contributions are listed next:
\begin{itemize}
    \item We derive a closed-form expression for the $N=2$-element \ac{RIS}, corresponding to the simplest case with no available solution to the best of our knowledge.
    \item For the $N=3$-element \ac{RIS}, we show that a closed-form optimal configuration, expressed as a finite expression of elementary functions of the scenario parameters, does not exist in general, formalized in Theorem~\ref{thm:N3}.
    \item Theorem~\ref{thm:N3} is further generalized to arbitrary \ac{MIMO} scenarios, with or without direct channel blockage, to conclude that the \ac{RIS}-aided \ac{MIMO} capacity maximization does not admit a closed-form solution through a finite expression of elementary functions of the scenario parameters.
\end{itemize}

The rest of the paper is organized as follows. Section~\ref{sec:syst_mod} presents the \ac{RIS}-aided \ac{SIMO} scenario, and formulates the capacity optimization problem. Section~\ref{sec:RIS_opt} characterizes the availability of closed-form solutions to the \ac{RIS}-aided \ac{SIMO} capacity optimization problem. Section~\ref{sec:gen} generalizes the closed-form unsolvability argumets to arbitrary \ac{MIMO} scenarios. Section~\ref{sec:conc} concludes the paper with some final remarks.

\section{System Model and Problem Formulation}\label{sec:syst_mod}
We consider a narrowband \ac{SIMO} where a single-antenna transmitter communicates with an $M$-antenna receiver with the help of a \ac{RIS}.\footnote{The \ac{MISO} counterpart has trivial connection with the considered \ac{SIMO} scenario, so that the results are also applicable to that case.} The received symbol may be expressed as
\begin{equation}\label{eq:SIMO}
    \bs{y}=\bs{h}(\bs{\phi})s+\bs{n},
\end{equation}
where $s$ is the transmitted symbol, with $\mathbb{E}\{\vert s \vert^2
\}=E_s$, $\bs{n}\sim \mathcal{CN}(\bs{0}, N_0 \mathbf{I})$ is the \ac{IID} noise vector, and $\bs{h}(\bs{\phi})$ is the $M\times 1$ narrowband channel, which depends on the \ac{RIS} configuration $\bs{\phi}$. Assuming the direct channel is blocked, we may write 
\begin{equation}\label{eq:simo_ris_ch}
    \bs{h}(\bs{\phi}) = \bs{H}_{\mrm{R}}\diag(\bs{h}_{\mrm{T}})\bs{\phi}
\end{equation}
where $\bs{H}_{\mrm{R}}$ is the $M\times N$ channel matrix between the \ac{RIS} and the receiver, $\bs{h}_{\mrm{T}}$ is the $N\times1$ channel vector between the \ac{RIS} and the transmitter, and $\vert\phi_n\vert=1$ are the lossless reconfigurable reflection coefficients of \ac{RIS} element $n$, which are fixed for every coherence block.

In the \ac{SIMO} (\ac{MISO}) scenario, maximizing capacity is equivalent to maximizing \ac{SNR}.\footnote{Note that under optimal Gaussian signaling the capacity is given by $\log_2(1+\eta)$, with $\eta$ denoting the postprocessed \ac{SNR}, whose maximization is equivalent to maximizing $\eta$ due to the monotonically increasing property of the logarithm. } In this sense, the optimal equalization for a given \ac{RIS} configuration corresponds to \ac{MRC}, leading to a post-processed symbol
\begin{equation}
\begin{aligned}
    z=&\bs{h}^\mrm{H}(\bs{\phi})\bs{y}\\
    =&\bs{\phi}^\mrm{H}\diag(\bs{h}^*_{\mrm{T}})\bs{H}_{\mrm{R}}^\mrm{H}\bs{H}_{\mrm{R}}\diag(\bs{h}_{\mrm{T}})\bs{\phi}s+\bs{\phi}^\mrm{H}\diag(\bs{h}^*_{\mrm{T}})\bs{H}_{\mrm{R}}^\mrm{H} \bs{n}
\end{aligned}
\end{equation}
The resulting post-processed \ac{SNR} is given by
\begin{equation}\label{eq:eta}
\eta(\bs{\phi})=\frac{E_s}{N_0}\bs{\phi}^\mrm{H}\diag(\bs{h}^*_{\mrm{T}})\bs{H}_{\mrm{R}}^\mrm{H}\bs{H}_{\mrm{R}}\diag(\bs{h}_{\mrm{T}})\bs{\phi}.
\end{equation}
The optimum \ac{RIS} configuration is then found by solving a quadratic optimization problem with uni-modulus constraints
\begin{equation}\label{eq:opt_prob}
\begin{aligned}
    \arg \max_{\bs{\phi}}& \;\bs{\phi}^\mrm{H}\bs{R}\bs{\phi}\\
    \mrm{s.t. }& \vert\phi_n\vert=1,  
\end{aligned}
\end{equation}
where we have
\begin{equation}\label{eq:R_mat}
    \bs{R}=\frac{E_s}{N_0}\diag(\bs{h}^*_{\mrm{T}})\bs{H}_{\mrm{R}}^\mrm{H}\bs{H}_{\mrm{R}}\diag(\bs{h}_{\mrm{T}}).
\end{equation}
Arbitrary $\bs{h}_\mrm{T}$ and $\bs{H}_{R}$, e.g., random realizations in \ac{IID} Rayleigh fading, may generate arbitrary $\bs{R}$ with the only constraint that it should be a (Hermitian) positive semi-definite matrix of rank $\mrm{rank}(\bs{R})\leq \min(M,N)$. Assuming $M\geq N$, which is reasonable under the particularizations of $N=2$ and $N=3$ discussed in Section~\ref{sec:RIS_opt}, we can generically make no assumptions on $\bs{R}$ other than the positive semidefinitess property. This property will further translate generically to positive definiteness, since the positive semi-definite matrices with one or more zero eigenvalues correspond to a set of measure zero in the space of positive semi-definite matrices.

The goal of this work is to characterize whether a closed-form solution solution for \eqref{eq:opt_prob} exists for general $\bs{R}$.

\section{RIS Capacity Optimization}\label{sec:RIS_opt}
The optimization defined in \eqref{eq:opt_prob} corresponds to a maximization of a smooth differentiable function over a compact set defined by the uni-modulus constraints. By the extreme value theorem (see, e.g., \cite[Theorem~27.4]{topology}), we know that a global solution should exist. Let us consider the parametrization defined by $\phi_n=e^{\mrm{j}\varphi_n}$, where $\bs{\varphi}=[\varphi_1,\dots,\varphi_{N}]^\mrm{T}\in\mathbb{R}^{N\times 1}$ is now an unconstrained vector. Note that considering the restriction $\varphi_n\in[0,2\pi)$ is not formally required due to the intrinsic periodicity of the complex exponential. We can then transform \eqref{eq:opt_prob} into the unconstrained optimization problem
\begin{equation}\label{eq:opt_prob_unc}
\begin{aligned}
    \arg \max_{\bs{\varphi}}& \;f(\bs{\varphi}),
\end{aligned}
\end{equation}
where the objective function corresponds to $$f(\bs{\varphi})=[e^{-\mrm{j}\varphi_1},\dots,e^{-\mrm{j}\varphi_N}]\;\bs{R}\;[e^{\mrm{j}\varphi_1},\dots,e^{\mrm{j}\varphi_N}]^\mrm{T}.$$
In this uncostrained optimization setting, which can be seen as an optimization over a manifold defined by the constraint set in \eqref{eq:opt_prob} due to the smoothness of the involved maps, we have that any maximizer should be given by a stationary point (see, e.g., \cite[Proposition~4.5]{smooth_opt}). Considering \cite[Proposition~4.6]{smooth_opt} the optimal \ac{RIS} configuration should thus fulfill
\begin{equation}\label{eq:gradient}
    \nabla_{\bs{\varphi}}f(\bs{\varphi})=\bs{0},
\end{equation}
where $\nabla_{\bs{\varphi}}f(\bs{\varphi})$ corresponds to the standard gradient of the objective function with respect to $\bs{\varphi}$. Straightforward complex manipulation allows to express its $n$th entry as
\begin{equation}
\begin{aligned}
\big[\nabla_{\bs{\varphi}}f(\bs{\varphi})\big]_{n}=&2\Im\big(e^{-\mrm{j}\varphi_n}\sum_{i\neq n}r_{n,i}e^{\mrm{j}\varphi_i}\big),
\end{aligned}
\end{equation}
where $r_{n,i}$ is the $(n,i)$th entry of $\bs{R}$, fulfilling $r_{n,i}=r_{i,n}^{*}$.
\subsection{The $N=2$ case}
Let us start by considering a simplified setting with $N=2$ RIS elements. To the best of our knowledge, this case corresponds to the simplest scenario without an available closed-form solution in the literature (see \cite[Chapter~5]{ris_thesis}). 

\begin{figure}
    \centering
    \includegraphics[width=\linewidth]{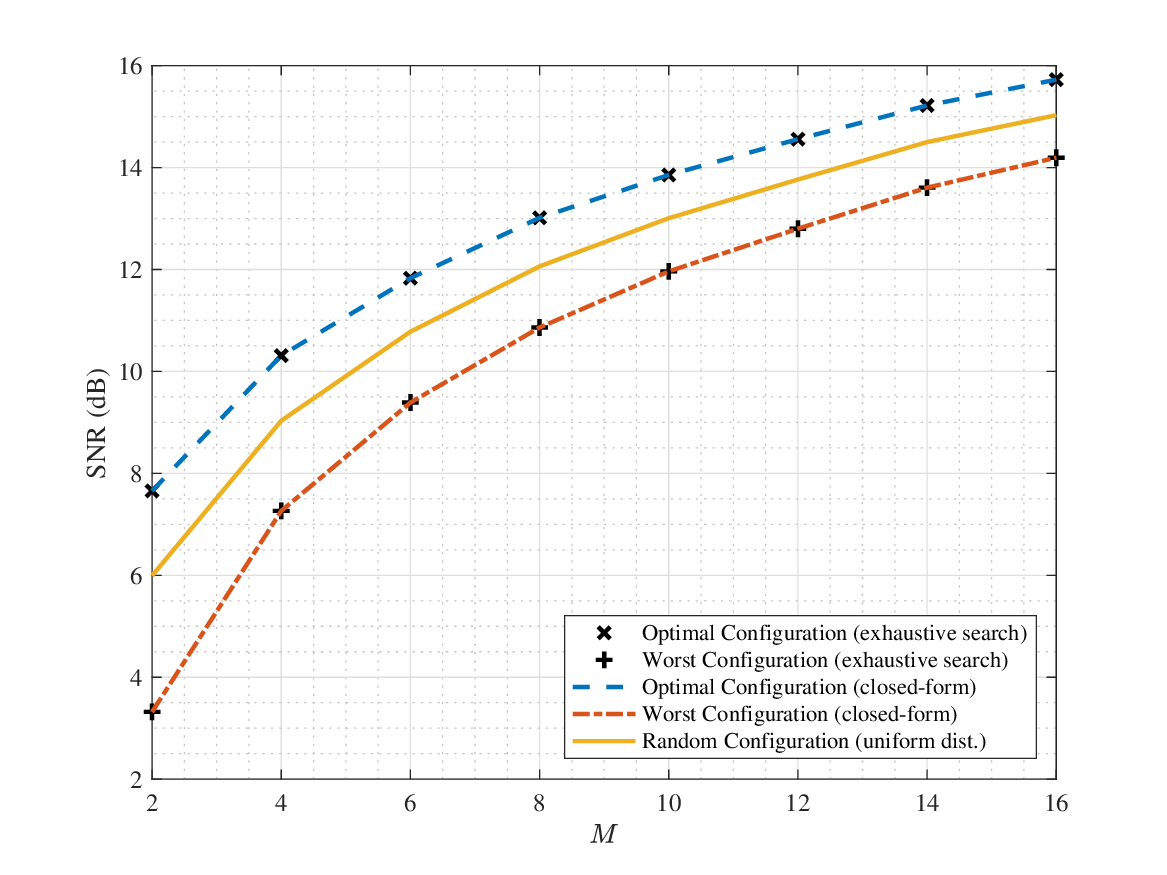}
    \caption{\Ac{SNR} versus $M$ for $N=2$ RIS configurations under IID Rayleigh fading channels with $E_s/N_0=0$ dB.}
    \label{fig:N_2}
\end{figure}

We start by realizing that a global phase shift applied to the \ac{RIS} has no effect on the objective function and we can select, without loss of generality, $\varphi_1=0$. The stationary points solving \eqref{eq:gradient} are then obtained by solving
\begin{equation}\label{eq:sys_N2}
    \left\{\begin{matrix}\Im(r_{1,2}e^{\mrm{j}\varphi_2})=0\\
    \Im(r_{2,1}e^{-\mrm{j}\varphi_2})=0.\end{matrix}\right.
\end{equation}
The system of equations \eqref{eq:sys_N2} is rank deficient, but since $r_{2,1}=r_{1,2}^*$, they both correspond to the same equation in $\varphi_2$. Assuming $r_{2,1}\neq0$,\footnote{For $r_{2,1}=0$ any \ac{RIS} configuration is optimal since they all lead to the same post-processed \ac{SNR}.} which is satisfied almost surely under generic $\bs{R}$, and restricting now to the interval $[0,2\pi)$ from the periodicity of the complex exponential, gives the stationary points
\begin{equation}\label{eq:closed_N_2}
    \varphi_2\in\{\angle(r_{2,1}), \angle(r_{2,1})+\pi\},
\end{equation}
where $\angle(\cdot)$ denotes complex argument. A simple evaluation allows identifying $\varphi_2=\angle(r_{2,1})$ as the global maximizer solving \eqref{eq:opt_prob_unc}, while the other point corresponds to a global minimizer. This is confirmed in Fig.~\ref{fig:N_2}, which shows that the \ac{SNR} versus number of receive antennas $M$ for the optimal and worst \ac{RIS} configuration associated to \eqref{eq:closed_N_2} are in agreement with the optimum and worst configurations found by exhaustive search with a resolution of 0.1 radians.

\subsection{The $N=3$ case}
Let us now consider a RIS with $N=3$. Assuming again $\varphi_1=0$ without loss of generality, the stationary points are obtained from the system of equations 
\begin{equation}\label{eq:sys_N3}
    \left\{\begin{matrix}\Im\big(r_{1,2}e^{\mrm{j}\varphi_2}+r_{1,3}e^{\mrm{j}\varphi_3}\big)=0\\
    \Im\big(r_{2,1}e^{-\mrm{j}\varphi_2}+r_{2,3}e^{\mrm{j}(\varphi_3-\varphi_2)}\big)=0\\
    \Im\big(r_{3,1}e^{-\mrm{j}\varphi_3}+r_{3,2}e^{\mrm{j}(\varphi_2-\varphi_3)}\big)=0
    ,\end{matrix}\right.
\end{equation}
which again corresponds to a consistent rank-deficient system of equations where we can remove one of the redundant equations, e.g., the last one, since the three left hand-sides sum to zero. Developing the imaginary part as a subtraction of conjugates, and operating under the variable substitution $x=e^{\mrm{j}\varphi_2}$ and $y=e^{\mrm{j}\varphi_3}$, leads to a polynomial system of the form
\begin{equation}\label{eq:sys_pol}
    \left\{\begin{matrix}ax^2y+by^2x-a^*y-b^*x=0\\
    -ax^2y-c^*x^2+cy^2+a^*y=0
    ,\end{matrix}\right.
\end{equation}
where $a=r_{1,2}$, $b=r_{1,3}$ and $c=r_{2,3}$. The stationary points should then correspond to solutions to \eqref{eq:sys_pol} satisfying the uni-modulus constraint.  Due to the fact that the objective function attains a minimum and a maximum at stationary points, as previously argued, at least two such solutions should exist. We can then compute the resultant of the two polynomials to get an equation in only one of the unknowns, e.g., $y$, that allows characterizing the $y$ coordinates of the solutions to \eqref{eq:sys_pol} (see, e.g., \cite{resultants}). This resultant is given by the determinant of the Sylvester matrix
\begin{equation}
    \bs{S} = \begin{bmatrix}
        ay & by^2-b^* & -a^* y & 0\\
        0 & ay & by^2-b^* & -a^* y\\
        -(ay+c^*) & 0 & cy^2+a^*y & 0\\
        0 & -(ay+c^*) & 0 & cy^2+a^*y
    \end{bmatrix}.
\end{equation}
Using standard determinant properties and operating the resulting expression gives
\begin{equation}\label{eq:det_Sylv}
    \mrm{det}(\bs{S}) = y \sum_{\ell=0}^{6} d_{\ell}y^{\ell}
\end{equation}
where we have
\begin{subequations}
\begin{equation}
    d_6 = d_0^* = -ab^2c,
\end{equation}
\begin{equation}
    d_5=d_1^* = a^2c^2-b^2(\vert a\vert^2+\vert c \vert^2) ,
\end{equation}
\begin{equation}
    d_4=d_2^* = 2a c \vert b\vert^2-b^2 a^* c^*,
\end{equation}
\begin{equation}
    d_3 = 2(\vert a\vert^2\vert b \vert^2-\vert a\vert ^2\vert c\vert^2+\vert b \vert^2 \vert c \vert^2).
\end{equation}
\end{subequations}
The roots of \eqref{eq:det_Sylv} that lie in the unit circle give one of the coordinates of the stationary points. The trivial root $y=0$ does not give a valid stationary point coordinate since it does not lie in the unit circle. We can thus factor this trivial root out and connect the $y$-coordinate of the valid stationary points to the roots of the degree $6$ polynomial
\begin{equation}\label{eq:poly_6}
    p(y)=\sum_{\ell=0}^{6} d_{\ell}y^\ell
\end{equation}
Note that the coefficients $d_{\ell}$ are factors of $\{r_{1,2}$, $r_{1,3}$, $r_{2,3}\}$ and their conjugates, so \eqref{eq:poly_6} is ensured to be of degree 6 whenever the $r_{1,2}\cdot r_{1,3} \cdot r_{2,3}\neq0$, which is fulfilled almost surely under generic $\bs{R}$. 

The Abel-Ruffini theorem \cite{abel_paper,abel_rufini}, says that the roots of generic polynomials of degree $5$ or more cannot be expressed in closed-form radical expressions, and considering the extension of this result by Arnold to arbitrary closed-form expressions of elementary functions \cite{arnold}. The structure of certain polynomials may still allow for a closed-form solution to exist, but it is enough to find a case with no closed-form solution to show generic unsolvability. The following theorem demonstrates that the structure of the polynomial in \eqref{eq:poly_6} respects this unsolvability property, which allows us to conclude that a closed-form solution to the RIS capacity optimization with $N=3$ does not generically exist.

\begin{thm}\label{thm:N3}
    The optimal configuration solving the generic \ac{RIS}-aided \ac{SIMO} capacity maximization problem, as equivalently formulated in \eqref{eq:opt_prob}, with $N=3$ and $M\geq 3$ cannot be characterized in closed-form through finite expressions of elementary functions of the scenario parameters.
\begin{proof}
    As seen above, one of the coordinates of the stationary points of \eqref{eq:opt_prob_unc}, which restrict the space of solutions to \eqref{eq:opt_prob}, is given by an elementary function of the roots of the degree 6 polynomial in \eqref{eq:poly_6}. By the Abel-Ruffini theorem \cite{abel_paper,abel_rufini}, combined with Arnold's extension \cite{arnold}, it is thus enough to find one case where the roots of this polynomial do not admit a finite radical expression to prove the theorem. A valid example of this, found using \textit{GPT-6 Astra}, corresponds to the following parameter combination
    \begin{equation}\label{eq:param_Gal}
        \begin{matrix}
            a = 1, & b=1+2\mrm{j}, & c = 2,
        \end{matrix}
    \end{equation}
    which determines a valid $\bs{R}$ matrix in \eqref{eq:opt_prob} due to their connection with the respective upper off-diagonal entries. Performing the variable substitution $y=\frac{t+\mrm{j}}{t-\mrm{j}}$ in \eqref{eq:poly_6} gives
    \begin{equation}\label{eq:q_t}
       q(t)= 9 t^6+18t^5-12t^4-16t^3+4t^2-2t+1,
    \end{equation}
    whose coefficients now lie in the field of rational numbers, $\mathbb{Q}$. Evaluating the Galois group of $q(t)$, which can be done using symbolic software as \textit{Sympy}, yields
    \begin{equation}\label{eq:Gal}
        \mrm{Gal}(q(t))\cong S_6,
    \end{equation}
    which corresponds to the symmetric group of degree 6, which is known to be a non-solvable group (see, e.g., \cite{algebra}). This proves that the roots of the polynomial \eqref{eq:q_t}, which can be mapped to roots of \eqref{eq:poly_6} through a finite radical expression, do not admit closed-form solutions via finite radical expressions. The generalization to rule out elementary functions follows from Arnold's generalization of the Abel-Ruffini theorem (see e.g., \cite{arnold}), with the specific details hereby omitted.  
\end{proof}
\end{thm}

\subsection{The $N\geq 4$ case}
For $N\geq 4$, general unsolvability is a direct consequence of Theorem~\ref{thm:N3}, since we can always find a parameter combination, namely a selection of $\bs{R}$ that degenerates to the $N=3$ case, for which no closed-form solution exists. We thus have the following corollary.

\begin{cor}\label{cor:N_4}
The optimal configuration solving the \ac{RIS}-aided \ac{SIMO} capacity maximization problem, as equivalently formulated in \eqref{eq:opt_prob}, with $N\geq3$ and $M\geq 3$ cannot be generally characterized in closed-form through finite expressions of elementary functions of the scenario parameters.
\begin{proof}
    If we can find one parameter combination where there is no closed-form solution, then we can conclude that no general closed-form solution exists. We can then consider an $\bs{R}$ matrix where its only non-zero block is a $3\times 3$ block along the diagonal, under which the problem degenerates to the $N=3$. Theorem~\ref{thm:N3} thus applies, showing that a general closed-form solution as stated does not exists.
\end{proof}
\end{cor}

\section{Further Generalizations}\label{sec:gen}
Using equivalent arguments as those leading to Corollary~\ref{cor:N_4}, we can generalize the close-form unsolvability of the capacity maximization to arbitrary RIS-aided \ac{MIMO} scenarios, both with and without a direct channel blockage. Consider a generalization of the system model in Section~\ref{sec:syst_mod} to a \ac{MIMO} setting where $K$ antennas, which may belong to one or several devices, transmit to an $M$ antenna receiver. The received symbol can now be expressed as
\begin{equation}
    \bs{y}=\bs{H} \bs{s}+\bs{n},
\end{equation}
where the noise vector follows the same considerations as in \eqref{eq:SIMO}, $\bs{s}$ is now the $K\times 1$ vector of transmitted symbols, whose covariance matrix $\bs{R}_{\bs{ss}}\triangleq \mathbb{E}\{\bs{s}\bs{s}^\mrm{H}\}$ can include the transmit power constraint as $\mrm{trace}(\bs{R}_{\bs{ss}})=E_s$, and $\bs{H}$ is now the $M\times K$ channel matrix given by
\begin{equation}
    \bs{H} = \bs{H}_\mrm{R} \diag(\bs{\phi}) \bs{H}_\mrm{T} + \bs{H}_\mrm{D},
\end{equation}
with $\bs{H}_\mrm{D}$ denoting the $M\times K$, $\bs{H}_\mrm{T}$ now being the $N\times K$ matrix between the \ac{RIS} and transmit antennas, and $\bs{H}_\mrm{R}$ defined as in \eqref{eq:simo_ris_ch}. The \ac{RIS} capacity maximization problem is directly derived from the \ac{MIMO} capacity \cite[Chap.~4]{mimo} as
\begin{equation}\label{eq:cap_max_MIMO}
\begin{aligned}
    \arg \max_{\bs{\phi}} & \log_2 \det \bigg(\mathbf{I}_{M} + \frac{1}{N_0}\bs{H}(\bs{\phi})\bs{R}_{\bs{ss}}^{\mrm{opt}}(\bs{\phi})\bs{H}^\mrm{H}(\bs{\phi})\bigg)\\
    &\mrm{s.t. } \vert\phi_n\vert=1, 
\end{aligned}
\end{equation}
where $\bs{R}_{\bs{ss}}^{\mrm{opt}}(\bs{\phi})$ is the optimal transmit covariance obtained by allocating power in the spatial modes of $\bs{H}(\bs{\phi})$ according to the waterfilling algorithm \cite{telatar}, or constrained versions whenever further restrictions are assumed, e.g., multi-user \ac{MIMO}. The equivalence between \eqref{eq:cap_max_MIMO} and \eqref{eq:opt_prob} for a specific channel parameter combination allows extending the unsolvability argument from Corollary~\ref{cor:N_4} to this case too. This is formalized in the following corollary.
\begin{cor}
    The optimal configuration solving the \ac{RIS}-aided \ac{MIMO} capacity maximization problem, formulated in \eqref{eq:cap_max_MIMO}, with $M\geq 3$ and $N\geq 3$, cannot be generally characterized in closed-form through finite expressions of elementary functions of the scenario parameters.
    \begin{proof}
        Again, it is enough with finding a parameter combination for which no closed-form solution exists to prove the statement. If we have an $\bs{H}_{\mrm{T}}$ for which all entries are zeros except those in the first column, and an $\bs{H}_{\mrm{D}}$ matrix with all entries equal to zero, the problem in \eqref{eq:cap_max_MIMO} is equivalent to the \ac{SIMO} capacity maximization \eqref{eq:opt_prob}, where $\bs{h}_{\mrm{T}}$ now corresponds to the first column of $\bs{H}_{\mrm{T}}$. Note that if $\bs{R}_{\bs{ss}}^{\mrm{opt}}(\bs{\phi})$ is optimized according to the waterfilling, it would allocate all the power in the first antenna, such that the capacity in \eqref{eq:cap_max_MIMO} can be transformed into $\log_2(1+\eta(\phi))$, with $\eta(\phi)$ as given in \eqref{eq:eta}, corresponding to a monotonically increasing function of $\eta(\phi)$. Corollary~\ref{cor:N_4} can then be directly applied to prove the statement.
    \end{proof}
\end{cor}

We have now shown that a solution to the \ac{RIS}-aided \ac{MIMO} capacity optimization cannot be generally characterized in closed form as a finite expression of elementary functions. This means that we cannot have a general algebraic expression of the parameters of the problem employing polynomials, radicals, or other elementary functions as $\exp$ or $\log$. However, the original \ac{MIMO} capacity derivation, whose solution can be identified with the characterization of $\bs{R}_{\bs{ss}}^{\mrm{opt}}$ in \eqref{eq:cap_max_MIMO}, is obtained from expressions using the eigenvalues and eigenvectors of the channel Gram matrix, $\bs{H}\bs{H}^\mrm{H}$. Such expressions do not classify as closed form solutions according to our previous the definition, since the eigenvalues are solutions of a polynomial equation whose degree coincides with the matrix rank (after removing the zero eigenvalues), which are thus generically unsolvable when $\mrm{rank}(\bs{H}\bs{H}^\mrm{H})\geq 5$. This means that there is still hope for a closed-form solution of the \ac{RIS}-aided \ac{MIMO} capacity maximization problem if we extend the search to expressions employing eigenvectors and eigenvalues of large matrices including the parameters of the problem. We close the paper with a final remark, that further delimits this closed-form space in the SIMO scenario.

\begin{rmk}
    Theorem~\ref{thm:N3} discards the availability of general closed-form solutions of the \ac{RIS}-aided \ac{MISO} capacity optimization problem given by finite expressions of elementary functions when $N=3$ and $M\geq 3$. However, the parameters of such problem are contained within the positive semi-definite matrix $\bs{R}$, defined in \eqref{eq:R_mat}. Since this matrix is $3\times3$ under $N=3$, we can also discard solutions given by eigenvalues and eigenvectors of $\bs{R}$, which have closed-form characterization via finite expressions of elementary functions as $\mrm{rank}(\bs{R})\leq 3 <5$. However, other arrangements of the parameters into matrices of rank greater or equal to 5 could still allow characterizing solutions through their egenvalues and eigenvectors. 
\end{rmk}

\section{Conclusion}\label{sec:conc}
We have studied the closed-form solvability of the \ac{RIS}-aided \ac{SIMO} (equivalently \ac{MISO}) capacity optimization problem with direct channel blockage. For the case with $N=2$ \ac{RIS} elements, corresponding to the simplest case with unknown closed-form solution, we have characterized the closed-form globally optimum \ac{RIS} configuration. For the case with $N=3$ \ac{RIS} elements, we have shown that the optimal \ac{RIS} configuration cannot be characterized in closed-form through a finite expression of elementary functions of the scenario parameters. This unsolvability argument has been generalized for $N\geq3$, as well as for arbitrary \ac{RIS}-aided \ac{MIMO} scenarios, with or without channel blockage, concluding that the \ac{RIS}-aided \ac{MIMO} capacity optimization problem does not admit in general a closed-form solution given by a finite expression of elementary functions of the scenario parameters.

\bibliographystyle{IEEEtran}
\balance
\bibliography{IEEEabrv,wax}

%
\IEEEpeerreviewmaketitle

\end{document}